\documentclass[paper]{JFM-FLM_Au}
\pdfmapfile{+newtx.map}
\usepackage{amsmath}
\usepackage{newtxmath}
\let\Delta\rmDelta
\newcommand*{\paperauthors}{Julian Olszewski\aff{1}${}^{\dagger}$,
  Zijian Liu\aff{1}${}^{\dagger}$
  \and Jie Xu\aff{1}}
\newcommand*{\paperaffiliations}{\aff{1}Department of Mechanical and Industrial Engineering,
  University of Illinois Chicago, Chicago, IL 60607, USA}
\newcommand*{\papercorrespondence}{Jie Xu, \email{jiexu@uic.edu}}
\newcommand*{\papershortauthors}{J. Olszewski, Z. Liu and J. Xu}
\newcommand{\paperfunding}{J. Olszewski gratefully acknowledges support from the Chancellor's
  Undergraduate Research Award (CURA), University of Illinois Chicago.}
\newcommand*{\paperconflicts}{The authors report no conflict of interest.}
\newcommand{\papercontributions}{\textbf{Julian Olszewski:} Conceptualization (equal); Funding acquisition (lead); Investigation (equal);
  Writing -- original draft (equal); Writing -- review \& editing (equal);
  Formal analysis; Data curation; Visualization.

  \textbf{Zijian Liu:} Conceptualization (equal); Investigation (equal);
  Writing -- original draft (equal); Writing -- review \& editing (equal);
  Formal analysis; Data curation; Visualization.

  \textbf{Jie Xu:} Conceptualization (equal); Methodology; Software; Supervision (lead); Writing -- review \& editing (equal).}
\newcommand*{\paperorcids}{J.~Olszewski, \url{https://orcid.org/0009-0006-2346-8097};\newline
  Z.~Liu, \url{https://orcid.org/0009-0000-6014-1268};\newline
  J.~Xu, \url{https://orcid.org/0000-0001-5765-7431}}
\newcommand*{\paperequalcontribution}{J. Olszewski and Z. Liu contributed equally to this work.}

\renewcommand*{\email}[1]{\href{mailto:#1}{#1}}
\usepackage{etoolbox}
\makeatletter
\patchcmd{\@maketitle}{(Received xx; revised xx; accepted xx)\hfill}{}{}{\PackageError{Manuscript}{the Received line was not removed}{}}
\patchcmd{\@maketitle}{\vspace*{10\p@}\addvspace{4.6pc}}{}{}{\PackageError{Manuscript}{the banner space is still there}{}}
\newcommand*{\plainfolios}{\def\@oddfoot{\hfil\normalfont\small\thepage}\def\@evenfoot{\normalfont\small\thepage\hfil}}
\renewcommand*{\ps@titlepage}{\let\@oddhead\@empty\let\@evenhead\@empty\plainfolios}
\apptocmd{\ps@headings}{\plainfolios}{}{\PackageError{Manuscript}{the footers were not changed}{}}
\makeatother
\lefttitle{\papershortauthors}
\righttitle{Depth-averaged streaming around a circular post}
\title{Frequency dependence of depth-averaged streaming around a circular post in a Hele-Shaw cell}
\author{\paperauthors}
\affiliation{\paperaffiliations}
\corresau{\papercorrespondence}
\newcommand{\dd}{\mathrm{d}}
\newcommand{\meanreal}{\mathop{\mathrm{Re}}}
\newcommand{\iu}{\mathrm{i}}
\hypersetup{pdftitle={Frequency dependence of depth-averaged streaming around a circular post in a Hele-Shaw cell},pdfauthor={Julian Olszewski, Zijian Liu, Jie Xu}}
\begin{document}
\raggedbottom
\maketitle
{\renewcommand{\thefootnote}{\ensuremath{\dagger}}\footnotetext{\paperequalcontribution}}
\begin{abstract}
When liquid oscillates past a circular post between parallel plates, the steady flow towards the post at some heights balances the return flow at others to leading order in the gap width. What sets the direction of the residual volume flux? We show that a thin layer along the post redistributes liquid around its circumference. At low frequencies it carries liquid towards regions of stronger oscillation. At high frequencies it carries liquid towards the stagnation points. The resulting depth-averaged Eulerian quadrupole reverses in the thin-gap limit at a full-gap squared Womersley number of about 87. We compare this flux with the displacement of ideal tracers averaged uniformly over starting heights. Stokes drift makes the mean tracer motion reverse at a lower frequency. In a wider gap, calculations at a single frequency show that the mean tracer motion along the forcing axis can be inwards near the post and outwards farther away. The volume flux is inwards at both positions.
\end{abstract}
\par\vskip9pt plus1pt minus1pt\vskip14.5pt\hrule\vskip18pt

\section{Introduction}\label{sec:intro}
When liquid oscillates past a post in a Hele-Shaw cell, a particle moving towards the post can pass above another moving away from it \citep{ZhangRallabandi2023Streaming}. Eddies around posts can trap particles \citep{LutzChenSchwartz2005StreamingEddies,LutzChenSchwartz2006Tweezers}. In applications that use streaming to control or pump liquid \citep{HashmiEtAl2013MicroflowControl,GaoEtAl2020BidirectionalMicropump}, the volume of liquid crossing a fixed section also matters. The opposing flows cancel across the depth to leading order in the gap width. The direction of the residual flux thus depends on a higher-order contribution.

For a circular post, the far-field quadrupolar component found by \citet{Shih1970UnsteadyHeleShaw} decays as the inverse cube of distance and has zero depth integral (supplementary section S1). \citet{ZhangRallabandi2023Streaming} explained the reversal across the depth. They calculated the displacement of the primary oscillation by the no-slip layer along the post and the associated Stokes drift. They anticipated a correction of the same order to the Eulerian streaming and left it undetermined. \citet{BarcenasLuqueEtAl2024Post} computed both contributions to tracer motion and identified the onset of counter-rotating outer vortices in the midplane. The direction of the depth-integrated flux cannot be inferred from this change in midplane topology.

Two limits suggest how the layer acts on the outer flow. In steady Hele-Shaw flow the no-slip layer displaces the outer flow \citep{Thompson1968SecondaryFlow,DingWangRoper2026ThinGap}. This displacement enters higher-order descriptions of shallow channels \citep{GatFrankelWeihs2009HigherOrderHeleShaw}. Inertia \citep{Riegels1938HeleShaw,Balsa1998SecondaryFlow,KlettnerSmith2022Inertia} and wall curvature \citep{Balsa1998SecondaryFlow,GuglielminiEtAl2011CornerFlows} can also drive motion across the gap.

At high frequency an oscillatory boundary layer produces a mean slip \citep{Nyborg1958Boundary,Riley2001SteadyStreaming,RednikovSadhal2011InnerStreaming,BachBruus2018CurvedCavities}. Related studies treat low-frequency streaming in deforming cavities \citep{LiuEtAl2026CavityStreaming} and streaming past a confined cylinder with vertical velocity neglected \citep{WillisHohenegger2024Quasi3DStreaming}. At intermediate frequencies, the layer along the post interacts with both plates. Vertical motion then enters the mean tangential force even for a thin gap.

We determine the quadratic tangential flux in this layer. Wherever the flux increases along the wall, the layer draws liquid from the outer flow. This exchange sets the first non-zero Eulerian depth mean. For a circular post we find that increasing the frequency reverses the exchange and hence the entire outer quadrupole in the thin-gap limit. We then compare the direction of that flux with the mean displacement of ideal tracers, first in the thin-gap limit and then at fixed distances from the post in finite gaps.

\section{Ordered expansion and transverse problem}\label{sec:setting}
\subsection{Geometry, means and scales}
\begin{figure}
\centering
\includegraphics[width=\textwidth]{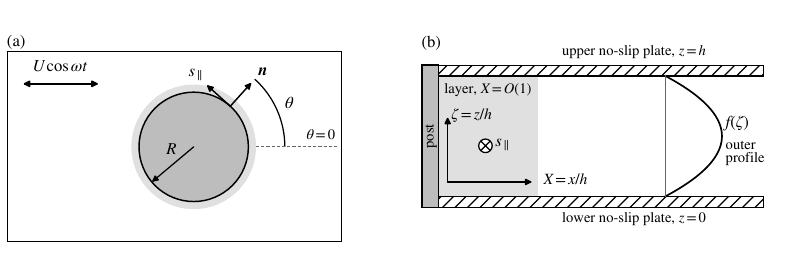}
\caption{Geometry of the post and its lateral wall layer. (a) Fixed post of radius $R$ spanning a gap $h$ between stationary plates. The forcing axis is $\theta=0$, the normal $\boldsymbol n$ points into the liquid and $s_\parallel$ measures arc length. Shading marks the lateral layer. (b) Section across that layer with $X=x/h$ measured from the post and $\zeta=z/h$ from the lower plate. The direction of increasing $s_\parallel$ is into the page. The primary velocity approaches the plate profile $f(\zeta)$ away from the post. Distances are schematic.}\label{fig:setup}
\end{figure}

An incompressible Newtonian liquid of density $\rho$ and kinematic viscosity $\nu$ occupies the full gap $0<z<h$ between stationary no-slip plates. The midplane is $z=h/2$. A fixed circular post of radius $R$ spans the gap (figure~\ref{fig:setup}). The normal points from the solid into the liquid and equals $+\boldsymbol e_r$ on the post. At leading order in the gap, the depth-mean primary flow outside the lateral layer has a common temporal phase, so its potential amplitude is real. The gap profile and the lateral displacement keep their own phases. Let $U$ be the peak depth-mean speed scale, $\omega$ the angular frequency and $L$ the horizontal length scale. We define
\begin{equation}
 H=\frac{h}{L},\qquad W=\mathrm{Wo}^2=\frac{\omega h^2}{\nu},\qquad
 \alpha=\frac{U}{\omega L} .\label{eq:scales}
\end{equation}
We write $W$ for the squared Womersley number based on the full gap. With $\zeta=z/h$ the plate modes are sines on $(0,1)$ and the volume flux per unit width is $h$ times the depth mean. For $L=R$ the half-gap aspect ratio of \citet{ZhangRallabandi2023Streaming} is $\eta=H/2$. Their coordinates and Stokes-layer thickness are $z_{\rm ZR}=2\zeta-1$, $s_{\rm ZR}=2x/h$ for normal distance $x$, and $\delta_{\rm ZR}=(8/W)^{1/2}$. The half-gap squared Womersley number is $W/4$.

We first let the relative displacement $\alpha$ tend to zero and retain the term in $\alpha^2$. We then take $H\to0$ at fixed finite $W$. We require $\alpha\ll1$ and $\alpha^2W/H\ll1$. The latter is the Reynolds number based on $h$ and the mean speed scale $U^2/(\omega L)$.

At quadratic order the velocity contains a steady component and a second harmonic. Only the steady component survives period averaging. With the first harmonic written as $\meanreal[\widehat{\boldsymbol u}\exp(\iu\omega t)]$, its amplitude and the Eulerian mean satisfy
\begin{align}
 \iu\omega\widehat{\boldsymbol u}&=-\rho^{-1}\boldsymbol\nabla\widehat p+\nu\nabla^2\widehat{\boldsymbol u},
 &\boldsymbol\nabla\boldsymbol\cdot\widehat{\boldsymbol u}&=0,\label{eq:harmonic}\\
 \boldsymbol0&=-\rho^{-1}\boldsymbol\nabla\overline p+\nu\nabla^2\overline{\boldsymbol u}
 -\tfrac12\meanreal[(\widehat{\boldsymbol u}^{*}\boldsymbol\cdot\boldsymbol\nabla)\widehat{\boldsymbol u}],
 &\boldsymbol\nabla\boldsymbol\cdot\overline{\boldsymbol u}&=0.\label{eq:mean}
\end{align}
The bar denotes an Eulerian period mean at fixed position and the star complex conjugation. The horizontal depth mean is $\boldsymbol q=h^{-1}\int_0^h\overline{\boldsymbol u}_{\parallel}\,\dd z$. An ideal tracer also acquires a Stokes drift (\S\,\ref{sec:drift}).

Away from the lateral wall, the leading harmonic has the form $f(\zeta)\boldsymbol V$, where $\zeta=z/h$, $\boldsymbol V$ is a real depth-mean potential velocity and
\begin{equation}
 f(\zeta)=\frac{1-\cosh[\beta(\zeta-1/2)]/\cosh(\beta/2)}{1-\tanh(\beta/2)/(\beta/2)},
 \qquad \beta^2=\iu W,\qquad\int_0^1 f\,\dd\zeta=1 .\label{eq:f}
\end{equation}
We choose $\meanreal\beta>0$. The profile equation and dimensionless pressure drive are
\begin{equation}
 \iu f=P+Nf'',\qquad N=1/W,\qquad P=\frac{\iu}{1-\tanh(\beta/2)/(\beta/2)} .
\end{equation}

\subsection{Primary tangential and strain responses}
No slip slows the tangential oscillation near the wall. Where its amplitude varies along the wall, continuity requires motion across the layer and between the plates. We calculate the tangential profile $\phi$ and this transverse motion $\boldsymbol\chi$ first. Their interaction sets the steady velocity difference $w$ between the layer and the outer flow.

Let $s_\parallel$ be physical arc length and $x$ the normal distance into the liquid. Let $V_t,V_n$ be the tangential and normal components of $\boldsymbol V$. Taking $s_\parallel=0$ at the point of interest, expand the slowly varying tangential amplitude as $V_t=v_0+v_1s_\parallel$. Potentiality and continuity give $V_n=-v_1x$ at the required order. In $X=x/h$, $\zeta=z/h$, the tangential response per unit $V_t$ solves
\begin{equation}
 \iu\phi=P+N\Delta_\perp\phi,\qquad
 \phi|_{X=0}=\phi|_{\zeta=0,1}=0,\qquad\phi\to f\quad(X\to\infty),\label{eq:phi}
\end{equation}
where $\boldsymbol\nabla_\perp=(\partial_X,\partial_\zeta)$ and $\Delta_\perp=\partial_X^2+\partial_\zeta^2$. Its separation into odd sine modes gives the familiar primary lateral displacement
\begin{equation}
 \widehat\ell=\frac{\ell}{h}=\int_0^\infty\int_0^1(f-\phi)\,\dd\zeta\,\dd X .\label{eq:ell}
\end{equation}
The displacement is complex at finite frequency. Its low-frequency limit, about $0.315$ gap widths, is the value that \citet[equation 3.16]{Thompson1968SecondaryFlow} found for a cylinder in steady Hele-Shaw flow. The same value is the classical reduction, per side wall, of the effective width of a wide rectangular duct \citep[e.g.][]{DingWangRoper2026ThinGap}.

The along-wall gradient $v_1$ drives a normal and vertical velocity $hv_1\boldsymbol\chi$, with $\boldsymbol\chi=(\chi_X,\chi_\zeta)$. With the pressure variable $\Pi$, the response satisfies
\begin{align}
 \iu\boldsymbol\chi-N\Delta_\perp\boldsymbol\chi+\boldsymbol\nabla_\perp\Pi&=(-PX,0),
 &\boldsymbol\nabla_\perp\boldsymbol\cdot\boldsymbol\chi&=-\phi,\label{eq:chi}\\
 \boldsymbol\chi|_{X=0,\zeta=0,1}&=\boldsymbol0,
 &\boldsymbol\chi&\to(-(X-\widehat\ell)f,0).\label{eq:chimatch}
\end{align}
Substituting the far velocity into \eqref{eq:chi} gives the pressure gradient that matches the displacement, $\boldsymbol\nabla_\perp\Pi\to(-P\widehat\ell,0)$. Momentum, continuity, no slip and this matching condition together fix $\boldsymbol\chi$.

\subsection{A quadratic excess flux}
The tangential oscillation advects its own slowly varying amplitude. The transverse velocity advects the much steeper gradients across the layer. Both contribute to the mean tangential acceleration per unit $v_0v_1$,
\begin{equation}
 F_t=\tfrac12\meanreal\left[\phi^*\phi+\chi_X^*\partial_X\phi+
 \chi_\zeta^*\partial_\zeta\phi\right].\label{eq:force}
\end{equation}
The factor $1/2$ follows from period averaging real harmonics. In the outer region $F_t\to|f|^2/2$, and the outer mean tangential profile $g$, measured in $v_0v_1/\omega$, satisfies
\begin{equation}
 Ng''=G_0+\tfrac12|f|^2,\qquad g(0)=g(1)=0,\qquad\int_0^1g\,\dd\zeta=0 .\label{eq:g}
\end{equation}
With no imposed mean flow, continuity and impermeability give the integral constraint in \eqref{eq:g} (supplementary section S2). It fixes the mean pressure gradient $G_0$. Write $w$ for the tangential velocity in excess of $g$, with both velocities in units of $v_0v_1/\omega$. The common pressure gradient cancels on subtraction, leaving
\begin{equation}
 N\Delta_\perp w=F_t-\tfrac12|f|^2,\quad
 w(0,\zeta)=-g(\zeta),\quad w|_{\zeta=0,1}=0,\quad w\to0 .\label{eq:w}
\end{equation}
This defines a real dimensionless coefficient
\begin{equation}
 D(W)=\int_0^\infty\int_0^1w\,\dd\zeta\,\dd X,\qquad
 Q_t=\frac{h}{\omega}D(W)V_t\partial_{s_\parallel}V_t .\label{eq:flux}
\end{equation}
Thus $Q_t$ integrates the depth-mean tangential excess along the wall normal. It has units of area per time, and $hQ_t$ is the volume flux. The transverse problem determines $D$ independently of the obstacle radius.

\section{From the wall flux to a circular outer flow}\label{sec:closure}
\subsection{Conservation and curvature ordering}
For a smooth wall of curvature $\kappa$ with metric $J=1+\kappa x$, depth-averaged continuity is $\partial_x(Jq_n)+\partial_{s_\parallel}q_t=0$. Let $\boldsymbol q^{\mathrm{out}}$ be the weak outer Darcy velocity, defined outside the layer. Subtract it, extended to the wall, together with the outer zero-depth-mean streaming, and integrate the remaining layer excess from the no-slip wall into an overlap region. The wall is impermeable and the excess vanishes at the overlap. The outer flow therefore has the effective normal velocity
\begin{equation}
 \sigma=\boldsymbol q^{\mathrm{out}}\boldsymbol\cdot\boldsymbol n=-\partial_{s_\parallel}Q_t .\label{eq:walllaw}
\end{equation}
This is the excess-flux matching identity of \citet[Appendix A, equation A2]{ZhangRallabandi2023Streaming}, applied here to the quadratic Eulerian excess. It is an equivalent-source condition for the outer flow \citep{Lighthill1958DisplacementThickness}. The physical wall remains impermeable and $\oint\sigma\,\dd s_\parallel=0$ on a closed contour.

The leading transverse problem is locally straight. Curvature alters the primary tangential response by $O(h\kappa U)$. The slow tangential gradient of the centrifugal pressure enters one order later than the retained force. The leading normal--vertical recirculation carries zero depth-mean normal flux. Reflection along the wall excludes a tangential flux proportional to $\kappa V_t^2$ (supplementary section S3).

The primary displacement also changes the outer oscillation at order $H$. For a complex horizontal potential $\Phi$, the real part of $(\boldsymbol\nabla\Phi^*\boldsymbol\cdot\boldsymbol\nabla)\boldsymbol\nabla\Phi$ is $\boldsymbol\nabla|\boldsymbol\nabla\Phi|^2/2$. The same pressure adjustment as in \eqref{eq:g} therefore cancels the depth mean driven by this term. The imaginary part contributes to tracer drift.

\subsection{Circular coefficient}
\begin{figure}
\centering
\includegraphics[width=\textwidth]{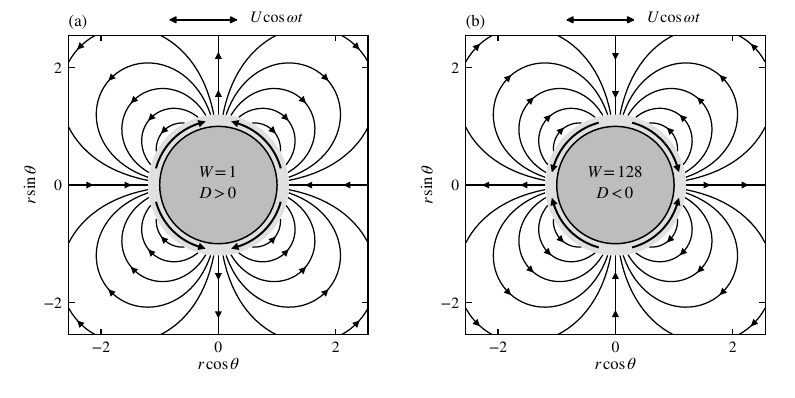}
\caption{Leading-order Eulerian depth-mean quadrupole around a circular post in a uniform oscillation ($n=1$) at (a) $W=1$, where $D>0$, and (b) $W=128$, where $D<0$. Streamline arrowheads show the outer flow of \eqref{eq:circleK}. Arrows in the schematic lateral layer show $Q_t\propto D\sin2\theta$. The forcing axis is horizontal. The layer width is schematic.}\label{fig:quad}
\end{figure}

For a circle set $L=R$ and scale the radius $r$ by $R$. Let $n$ be the positive integer angular mode of the incident oscillation. The exterior potential is $UR(r^n+r^{-n})\cos(n\theta)$, with amplitude scale $U$ equal to the far-field speed for uniform forcing ($n=1$). On the wall,
\begin{equation}
 V_t=-2nU\sin(n\theta),\qquad
 \partial_{s_\parallel}V_t=-\frac{2n^2U}{R}\cos(n\theta) .\label{eq:circleV}
\end{equation}
Equations~\eqref{eq:flux} and \eqref{eq:walllaw} give
\begin{equation}
 \begin{aligned}
 \sigma&=-\frac{4n^4DhU^2}{\omega R^2}\cos(2n\theta),\\
 \frac{q_r^{\mathrm{out}}}{U^2/(\omega R)}&=H K_{2n} r^{-2n-1}\cos(2n\theta),
 \quad K_{2n}=-4n^4D .
 \end{aligned}\label{eq:circleK}
\end{equation}
The subscript of $K$ is the angular harmonic of the mean flow. The decay follows from a harmonic Darcy potential. For the uniform incident oscillation, $n=1$ and $K_2=-4D$. Positive $D$ gives inward mean flow on the forcing axis and outward flow transverse to it. Figure~\ref{fig:quad} shows the reversal when $D$ changes sign. The flow is of order $H$ relative to $U^2/(\omega R)$, the scale of the leading depth-resolved streaming.

\section{Frequency dependence and reversal}\label{sec:strip}
\begin{figure}
\centering
\includegraphics[width=\textwidth]{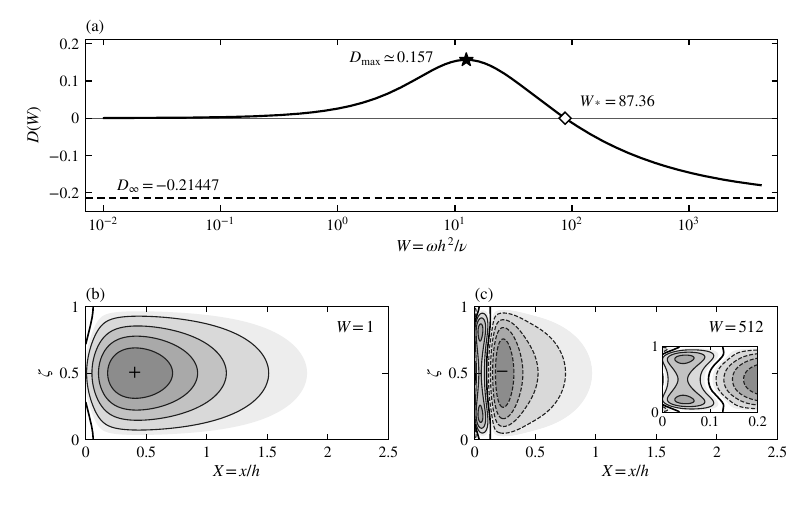}
\caption{Frequency dependence of the wall-layer flux. (a) $D(W)$ from 141 Chebyshev solutions. The dashed line gives the high-frequency limit. Additional solutions locate the zero (diamond) and maximum (star). (b,c) Tangential velocity excess $w$ at (b) $W=1$ and (c) $W=512$, divided by its largest magnitude in each panel ($0.0408$ and $0.502$). Darker shading indicates larger magnitude. Thin solid and dashed lines mark positive and negative contours at intervals of $0.2$. The thick line marks zero. The inset in (c) shows the narrow positive region near the wall for $0\leq X\leq0.2$.}\label{fig:strip}
\end{figure}

The computed flux coefficient changes sign once over $0.01\leq W\leq4096$, at $W_*=87.36$ (figure~\ref{fig:strip}a). Independent strip calculations agree on either side of the zero (supplementary table S2). Supplementary section S10 gives the interpolation and selected coefficients.

To see why the flux reverses, write $V_t\partial_{s_\parallel}V_t=\tfrac12\partial_{s_\parallel}(V_t^2)$ in \eqref{eq:flux}. At low frequency, the outer pressure gradient ($G_0\to-27/35$) offsets the net flow that convection would drive between the plates. No slip weakens convection near the post while the pressure drive persists. The integrated excess is positive, even though the local velocity excess changes sign. The regular low-frequency expansion and conjugate-frequency symmetry give (supplementary section S5)
\begin{equation}
 D(W)=d_0W+O(W^3),\qquad d_0\simeq0.02604 .\label{eq:lowW}
\end{equation}
The layer therefore carries liquid towards larger oscillation speeds. For a circle the tangential speed vanishes on the forcing axis. Flux away from each of these stagnation points draws liquid in along the axis.

At high frequency the lateral Stokes layer has thickness $\delta=(2\nu/\omega)^{1/2}$. Its classical limiting slip is $-3V_t\partial_{s_\parallel}V_t/(4\omega)$ \citep{Nyborg1958Boundary,Riley2001SteadyStreaming}. This slip carries liquid towards the stagnation points. The plate layers also select the zero-depth-mean core profile \citep[\S\,3.2]{ZhangRallabandi2023Streaming}. Combining these responses and integrating the remaining half-strip excess gives the formal limit (supplementary section S10)
\begin{equation}
 D_\infty=-\frac{7\upzeta(3)}{2\uppi^3}-\frac{93\upzeta(5)}{4\uppi^5}
 =-0.21447 ,\label{eq:highW}
\end{equation}
where $\upzeta$ is the Riemann zeta function. The negative flux reverses the outer quadrupole. The distance of the computed values from the limit falls as $W^{-1/2}$. In particular, at $W=4096$, $D=-0.180$. The limit is taken after the amplitude expansion, so the restriction $\alpha\ll(H/W)^{1/2}$ tightens with frequency. Between the two limits, $D$ reaches a maximum of about 0.157 near $W=12.5$ before it falls through zero. A weighted integral of the layer equations shows that the convective forcing dominates the contribution from enforcing no slip on the outer profile in both limits (supplementary section S11).

The velocity excess $w$ changes sign within the layer. At $W=1$ it is positive through most of the layer, and its depth average rises from zero at the wall and stays positive throughout the layer (figure~\ref{fig:strip}b). Small negative regions lie near the corners between the wall and the plates, where the excess cancels the positive outer profile $g$ at the wall. At $W=512$ the depth average is positive within $0.11h$ of the wall, which contributes 0.017 to $D$, and negative farther out, which contributes $-0.137$ (figure~\ref{fig:strip}c). At $W_*$ the positive and negative areas of the depth-averaged excess cancel. For water with $\nu\simeq1.0\,\mathrm{mm}^2\,\mathrm{s}^{-1}$ and $h=100\,\upmu\mathrm m$, this threshold corresponds to about $1.4\,\mathrm{kHz}$.

In oscillatory flow past a cylinder in an unbounded fluid the relative extent of two opposing circulations depends on $\delta/R$ \citep{HoltsmarkEtAl1954Cylinder,RaneyEtAl1954Cylinder}. Here $\delta/R$ vanishes at every fixed $W$ in the thin-gap limit. The relevant length is the plate spacing. At $W_*$ the Stokes layer is about $0.15h$ thick. A vibrating beam spanning part of a gap can also produce an outward jet as inward vortices shrink \citep{CostalongaBrunetPeerhossaini2015Vibration}. In a wavy channel a two-frequency drive can reverse the net flux \citep{AlaminosQuesadaEtAl2023Wavy}. For the fixed post the depth-mean quadrupole reverses under single-frequency forcing, with zero net flux through any encircling contour.

\section{Eulerian flow and tracer drift}\label{sec:evidence}
\subsection{Two reversals in the thin-gap limit}\label{sec:drift}
An ideal tracer samples the oscillatory velocity along its trajectory. Its mean velocity to quadratic order is the sum of the Eulerian mean and the Stokes drift \citep{AlaminosQuesadaEtAl2023Array}. We average over starting heights with uniform weight. The leading outer oscillation has a common horizontal phase at each height and gives no drift. Displacement by the wall layer adds a dipole with a different phase. For a uniform oscillation in an unbounded exterior domain the drift and the Eulerian mean then have the same radial dependence and the same order in $H$. Along the forcing axis the mean radial tracer velocity is
\begin{equation}
 \frac{\langle u_{L,r}\rangle_z}{U^2/(\omega R)}
 =\frac{H}{r^3}K_L,\qquad K_L=K_2+K_S,\qquad
 K_S=-2\operatorname{Im}(\widehat\ell)\int_0^1|f|^2\,\dd\zeta .
 \label{eq:drift}
\end{equation}
Here $\langle\cdot\rangle_z$ denotes a full-depth average. The last expression follows by averaging the Stokes drift of \citet[equation A7]{ZhangRallabandi2023Streaming} (supplementary section S10). The Stokes drift points outwards on the forcing axis throughout the computed range. The Lagrangian depth mean reverses at a lower frequency, $W=53.0$, or about $0.84\,\mathrm{kHz}$ for the water-filled gap considered above. Between the two zeros the liquid crosses a fixed section towards the post. Tracers starting on that section sample different velocities as they move and, on average, end the period farther from the post.

\subsection{Full-gap calculations}
We solve \eqref{eq:harmonic} and \eqref{eq:mean} for all three velocity components without imposing the wall flux. The post and plates satisfy no slip. At the outer radius $r_b$ we prescribe the primary potential velocity multiplied by $f$ and zero Eulerian mean velocity. Fourier expansion in $\theta$ leaves a two-dimensional problem for each mode. We use quadratic velocity and linear pressure on triangles, with $12f_r$ elements across the gap and reference level $f_r=3$. We use spectral elements to resolve the oscillatory layers at high frequency and to locate the reversals (supplementary sections S6--S8 and S12).

\smallskip
\noindent\textit{Computational assistance.}\label{sec:assistance} The authors used Opus 5.5 and 5.6 (Anthropic, via Claude Code) and GPT 6.1--6.3 (OpenAI, via Codex) to check sources, develop code and analyse fields. The numerical results come from the solvers described here.

\subsection{Eulerian wall flux}\label{sec:circles}
To test the wall condition, we fit the two components of the Eulerian depth mean to a decaying quadrupole and a growing term induced by the outer boundary at $r_b=4$ (supplementary section S7). Extrapolation of the fitted outer field to $r=1$ gives $K_2^{\rm wall}$. The actual wall velocity vanishes at every frequency. We compare the fitted and predicted coefficients through the ratio
\begin{equation}
 \Gamma=\frac{K_2^{\rm wall}}{K_2}=-\frac{K_2^{\rm wall}}{4D(W)},\label{eq:circle_ratio}
\end{equation}
which tends to one as $H\to0$ away from the zero of $D$.

We locate the reversal directly from the zero of $K_2^{\rm wall}$. The three finite-gap zeros rise from $W=91.1$ at $H=0.025$ to 102.2 at $H=0.10$ and follow $W_*(1+1.70H)$ to within 0.06. The last mesh step, the fit windows on the finest mesh and a change of outer radius from 4 to 6 at $f_r=3$ each shift them by at most 0.03 (supplementary table S4). The fit is empirical over these three gaps. Spectral elements reproduce the wall zeros within $0.02$.

\begin{figure}
\centering
\includegraphics[width=\textwidth]{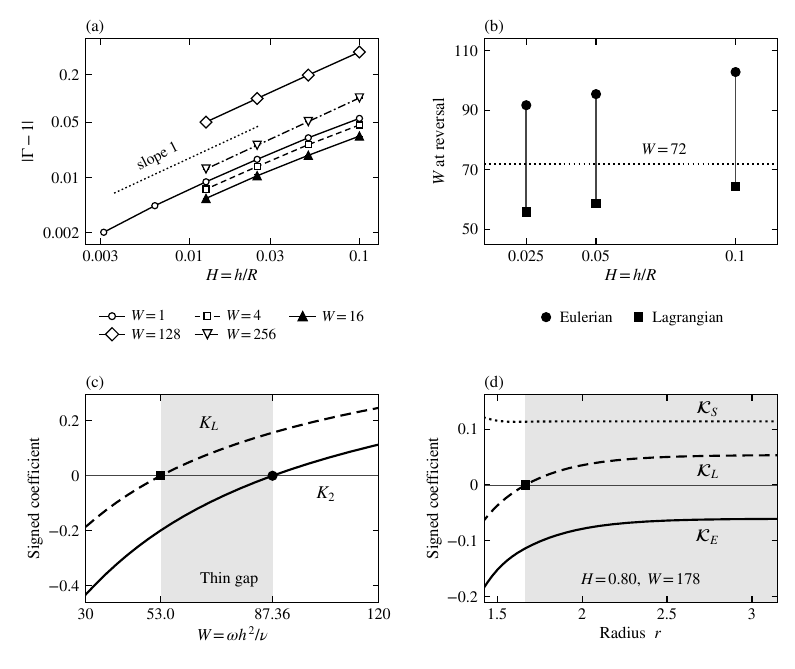}
\caption{Eulerian flow and tracer drift on the forcing axis. (a) Departure of the extrapolated wall coefficient from the thin-gap result at $r_b=4$. Open and filled symbols denote $\Gamma<1$ and $\Gamma>1$, respectively. The bars measuring the spread across fit windows are smaller than the symbols. Ratios at $W=0.25$ lie within 0.001 of those at $W=1$ and are omitted. (b) Local zeros at $r=1.5$, $r_b=4$. Lines join the two zeros for each gap. (c) Frequency dependence in the unbounded thin-gap limit. (d) Radial dependence at fixed frequency for $r_b=20$. In (c,d) solid and dashed curves show the Eulerian and Lagrangian means, respectively. The dotted curve in (d) gives the Stokes drift. Positive values denote outward motion. Shading marks opposite directions.}\label{fig:circle}
\end{figure}

The departure $|\Gamma-1|$ falls roughly in proportion to $H$ on both sides of the reversal (figure~\ref{fig:circle}a). At $H=0.0125$ it is at most 0.9\% for $W=0.25$--16, and refining the mesh from $f_r=3$ to 4 changes the ratio by at most 0.03\%. At $W=1$ the departure decreases to 0.2\% at $H=0.003125$. At $W=128,256$ the same refinement changes the ratio by up to 0.011 for $H=0.10,0.05$. For these frequencies we use the eighth-degree spectral results. At $H=0.0125$ the departure is 5.0\% at $W=128$ and 1.3\% at $W=256$.

\subsection{Reversal at a fixed position}
The growing mode shifts the Eulerian zero at $r=1.5$ to a value of $W$ about $0.6\%$ higher than the wall estimate. The difference falls to about $0.1\%$ with the boundary at six radii. We therefore compare the two velocities directly at the same radius. On the forcing axis we define
\begin{equation}
 \mathcal K_j(r)=\frac{r^3}{H}\frac{\langle u_{j,r}\rangle_z}{U^2/(\omega R)},
 \qquad j=E,S,L,\qquad \mathcal K_L=\mathcal K_E+\mathcal K_S .
 \label{eq:local}
\end{equation}
Here $E$, $S$ and $L$ denote the Eulerian mean, Stokes drift and Lagrangian mean, respectively. The factor $r^3$ allows comparison with \eqref{eq:drift} without assuming a radial power law. We compute $\mathcal K_S$ from the complex three-dimensional primary velocity at each frequency (supplementary section S12).

At $r=1.5$ and $r_b=4$, the Lagrangian zeros are $55.8$, $58.7$ and $64.4$ for $H=0.025$, $0.05$ and $0.10$, respectively. The corresponding Eulerian zeros are $91.7$, $95.4$ and $102.8$ (figure~\ref{fig:circle}b).

At $W=72$ the two means have opposite signs in all three gaps. At $H=0.10$ the Eulerian contribution is $-0.139$ and Stokes drift contributes $+0.174$, giving a tracer coefficient of $+0.035$. At $W=64$ the tracer drift is already outwards in the two smaller gaps but remains weakly inwards in the largest of these three.

\subsection{Dependence on distance from the post}\label{sec:spatial}
In the unbounded thin-gap limit the common $r^{-3}$ dependence fixes both zeros independently of position. When the distance to the post is comparable to the gap width, the two velocities need no longer have the same radial dependence. We test this at $H=0.80$ with $r_b=20$. From $r=1.5$ to $r=3$ the Lagrangian zero falls from $W=202.9$ to $151.5$ and the Eulerian zero from $279.4$ to $208.2$. The wall fit in \S\,\ref{sec:circles} does not predict these local zeros.

At $W=178$ the tracer motion reverses with distance along the forcing axis (figure~\ref{fig:circle}d). Between these radii $\mathcal K_S$ changes little, while $|\mathcal K_E|$ falls by more than half. The two balance at $r\simeq1.666$. The mean tracer motion is inwards at the nearer station and outwards at the farther one. The Eulerian flux is inwards throughout.

\subsection{Sensitivity to the shape of the post}\label{sec:shape}
Changing the wall shape can reorganize streaming vortices \citep{BhosaleEtAl2020ShapeCurvature,ChanEtAl2022GeometryTopology}. As a check on the local flux law we perturb the post to $r=1+\varepsilon\cos3\theta$ at $W=1$. Transferring the normal velocity back to the reference circle gives the derivatives at $\varepsilon=0$ (supplementary section S4)
\begin{equation}
 K_1^{(1)}=0,\qquad K_3^{(1)}=36D,\qquad K_5^{(1)}=-80D .\label{eq:shapeK}
\end{equation}
The ratios of the computed third and fifth harmonics to their predictions approach unity as the gap narrows (supplementary table S1). On the finest triangular mesh at each gap the magnitude of the first harmonic is below $0.002D$.

\section{Discussion and conclusions}\label{sec:discussion}\label{sec:conclusions}
The tangential flux in the no-slip layer along the post sets the first non-zero Eulerian depth mean. Its variation around the post draws liquid in along the forcing axis at low frequency and expels it at high frequency. On this axis Stokes drift points outwards in both regimes. In the thin-gap limit the mean tracer motion reverses at $W=53.0$, before the Eulerian flux reverses at $W=87.36$ (figure~\ref{fig:circle}c). In a wider gap even the sign of the mean tracer displacement can depend on where the particles start along the axis.

The flow in a single plane can keep its direction through both reversals. Our leading midplane direction changes near $W=442$, consistent with \citet[figure~2c]{ZhangRallabandi2023Streaming}. Measurements in symmetry planes resolve local circulations \citep{LutzChenSchwartz2005StreamingEddies,VishwanathanJuarez2019Viscometry,BarcenasLuqueEtAl2024Post}. The three experiments of \citet[\S\,4.2]{ZhangRallabandi2023Streaming} used different gap ratios. At the corresponding parameters our circular-domain calculations give inward motion for both depth means at $r=1.5$ and $3$ (supplementary section S12). The experiments report speeds and projected paths with unknown depth weights, so they do not test these signed means. Preferential sampling may persist even under full-depth illumination \citep{PolezhaevTeryokhina2025SoluteTransport}.

Three-dimensional tracking has resolved drift along confined streaming orbits \citep{RallabandiEtAl2015ConfinedStreaming}. A direct test would compare signed radial displacements over one period for tracers starting at two distances on the forcing axis. At each station one would group repeated measurements by initial height and give equal weight to equal depth intervals. Dividing by the period and subtracting the Stokes drift gives the Eulerian depth mean. For the circular post this requires only the complex radial and azimuthal amplitudes as functions of depth (supplementary section S12). Phase-resolved measurements around a ring can recover both. Off-axis data are essential since the azimuthal velocity vanishes on the axis.

\begin{bmhead}[Acknowledgements.]
The authors gratefully acknowledge the Advanced Cyberinfrastructure for Education and Research (ACER) group at the University of Illinois Chicago for providing computational resources on the Lakeshore cluster and services used in this work (\url{https://acer.uic.edu}). The authors also used the tools in \S\,\ref{sec:assistance} for editing. The authors take responsibility for the accuracy and originality of the work.
\end{bmhead}

\ifx\paperfunding\empty\else\begin{bmhead}[Funding.]\paperfunding\end{bmhead}\fi
\ifx\paperconflicts\empty\else\begin{bmhead}[Declaration of interests.]\paperconflicts\end{bmhead}\fi
\begin{bmhead}[Data availability statement.]
The authors will make the final version of the data and code publicly available through INDIGO after peer review (\url{https://doi.org/10.25417/uic.35470096}).
\end{bmhead}
\ifx\paperorcids\empty\else\begin{bmhead}[Author ORCIDs.]\paperorcids\end{bmhead}\fi
\ifx\papercontributions\empty\else\begin{bmhead}[Author contributions.]\papercontributions\end{bmhead}\fi

\end{document}


\raggedbottom
\maketitle
{\renewcommand{\thefootnote}{\ensuremath{\dagger}}\footnotetext{\paperequalcontribution}}

\section{Conventions and earlier results}\label{sec:si_order}
With $h$ the full gap, $H=h/L$ and $N=1/W=\nu/(\omega h^2)$, we retain the term in $\alpha^2$ before taking $H\to0$ at fixed $W$.

For \citet[equations 62a--c]{Shih1970UnsteadyHeleShaw}, continuity gives $\bar G'=4\bar F$. Plate impermeability gives $\bar G(\pm1)=0$, hence $\int_{-1}^1\bar F\sdd z=0$. The curves in his figure~9b show only one sign.

In \citet{ZhangRallabandi2023Streaming}, $F_\parallel=g/2$ and $A=2H\widehat\ell$ in (A6) \citep[see also][]{Zhang2025ElastoinertialDissertation}.

\section{The straight-wall problem}\label{sec:si_strip}
With $X=x/h$ and $\zeta=z/h$, expanding $f$ in sines and taking $\operatorname{Re}\lambda_j>0$ gives

\begin{align}
 \phi&=f-\sum_{j\ \mathrm{odd}}a_j\sin(j\uppi\zeta)\mathrm{e}^{-\lambda_jX},\quad
 a_j=2\int_0^1 f\sin(j\uppi\zeta)\sdd\zeta,\quad
 \lambda_j^2=j^2\uppi^2+\iu W,\label{eq:si_modes}\\
 \widehat\ell&=\ell/h=\int_0^\infty\int_0^1(f-\phi)\sdd\zeta\sdd X
 =\sum_{j\ \mathrm{odd}}\frac{2a_j}{j\uppi\lambda_j}.
 \label{eq:si_ell}
\end{align}
For odd $j$, $a_j=4WP/(j\uppi\lambda_j^2)$. As $W\to0$, $WP\to12$ and $a_j\to48/(j\uppi)^3$, giving
\begin{equation}
 \widehat\ell(0)=96\sum_{j\ \mathrm{odd}}\frac{1}{(j\uppi)^5}=\frac{93\upzeta(5)}{\uppi^5}=0.31512.
 \label{eq:si_ell0}
\end{equation}
Two walls reduce the width in units of $h$ by $186\upzeta(5)/\uppi^5=0.63025$ \citep{DingWangRoper2026ThinGap}.

The outer tangential mean in units of $V_t\partial_{s_\parallel}V_t/\omega$ satisfies
\begin{equation}
 Ng''=G_0+|f|^2/2,\qquad g(0)=g(1)=0,\qquad \int_0^1g\sdd\zeta=0.
 \label{eq:si_g}
\end{equation}
The outer momentum balance is
\begin{equation}
 \nu\,\partial_z^2\overline{\boldsymbol u}=\sgrad\left(\frac{\overline p}{\rho}\right)+\frac{|f|^2}{2}\,\sgrad\left(\frac{|\boldsymbol V|^2}{2}\right).
 \label{eq:si_outer_mean}
\end{equation}
Set $\overline p/\rho=G_0|\boldsymbol V|^2/2+P_e$. The remaining depth mean, $-(h^2/12\nu)\sgrad P_e$, is solenoidal and has zero normal component at the wall to leading order. Thus $P_e$ is harmonic and constant for zero imposed mean flow. The layer changes the wall condition at the next order.

Multiplying \eqref{eq:si_g} by $\zeta(1-\zeta)$ and integrating twice by parts gives $G_0=-3\int_0^1\zeta(1-\zeta)|f|^2\sdd\zeta$. This yields $-27/35$ for the quasi-static profile and $-0.77140446$ at $W=1$.

\section{Flux, curvature and conservation}\label{sec:si_curvature}
Write $Q_t=hD(W)V_t\partial_{s_\parallel}V_t/\omega$ for the integrated tangential excess. The volume flux is $hQ_t$.

For signed curvature $\kappa$, $J=1+\kappa x$. At the wall $\partial_xV_t=-\kappa V_t$ and $\partial_xV_n=-\partial_{s_\parallel} V_t$. The $O(h\kappa v_0)$ tangential correction enters convection with a slow derivative or through $\kappa u_tu_n$, one order later. Reflection $s_\parallel\mapsto-s_\parallel$ reverses $v_0,Q_t$ and preserves $v_1,\kappa$, excluding a term in $\kappa v_0^2$.

The centrifugal pressure variation $O(\rho h\kappa U^2)$ has tangential gradient $O(\rho hU^2/L^2)$. The associated transverse circulation carries no leading normal flux. Integrating $\partial_Xu_n+\partial_\zeta u_z=0$ between impermeable plates gives a constant flux, zero at the wall.

Integrating $\partial_x(Jq_n)+\partial_{s_\parallel}q_t=0$ for the localized excess gives $\sigma=-\partial_{s_\parallel}Q_t$ and $\oint\sigma\sdd s_\parallel=0$.

\section{Circle and infinitesimal-shape consequences}\label{sec:si_shape}
We scale the mean by $U^2/(\omega R)$, so $K_{2n}=-4n^4D$.

For $r=1+\varepsilon c(\theta)$, $c=\cos(3\theta)$, all shape results are derivatives at $\varepsilon=0$. The potential correction and tangential amplitude are
\begin{align}
 \Phi_1&=r^{-4}\cos(4\theta)-r^{-2}\cos(2\theta),\label{eq:si_phi_shape}\\
 V_t/U&=-2\sin\theta+\varepsilon[\sin(2\theta)-3\sin(4\theta)]+O(\varepsilon^2).
 \label{eq:si_tangent_shape}
\end{align}
The physical arc derivative is $\partial_{s_\parallel}=R^{-1}(1-\varepsilon c)\partial_\theta+O(\varepsilon^2)$. The first variation of the normal velocity at the displaced wall is
\begin{equation}
 \sigma_1/(HD)=36\cos(3\theta)-68\cos(5\theta).
 \label{eq:si_actual_shape}
\end{equation}
The base field is $(q_{0r},q_{0\theta})=-4HDr^{-3}(\cos2\theta,\sin2\theta)$. Transfer of location and normal to the reference circle gives
\begin{align}
 q_{1r}(1)&=\sigma_1-c\,\partial_rq_{0r}(1)+c'q_{0\theta}(1),\label{eq:si_transfer}\\
 \frac{-c\,\partial_rq_{0r}+c'q_{0\theta}}{HD}
 &=-6[\cos\theta+\cos(5\theta)]+6[\cos\theta-\cos(5\theta)].
 \label{eq:si_cancel}
\end{align}
The dipole terms cancel, the fifth harmonic gains $-12$, and the resulting coefficients are
\begin{equation}
 K_1^{(1)}=0,\qquad K_3^{(1)}=36D,\qquad K_5^{(1)}=-80D.
 \label{eq:si_shape_coefficients}
\end{equation}

\section{Quasi-static limit}\label{sec:si_balsa}
As $W\to0$, $f\to6y(1-y)$, $y=\zeta$, and $g=WG+O(W^3)$, where
\begin{align}
 G''&=-\frac{27}{35}+18y^2(1-y)^2,\qquad \int_0^1G\sdd y=0,\nonumber\\
 G&=\frac35y^6-\frac95y^5+\frac32y^4-\frac{27}{70}y^2+\frac3{35}y.\label{eq:si_low_g}
\end{align}
Rescaling $\Pi$ by $W$ and $w$ by $1/W$ gives a regular steady limit with $WP=12+6\iu W/5+O(W^2)$. Under $W\mapsto-W$, $(f,\phi,\boldsymbol\chi,\widehat\ell)$ are conjugated and $(P,\Pi)$ become their negative conjugates. The forcing is unchanged and $g,w$ change sign. Hence $D=d_0W+d_2W^3+O(W^5)$, with a low-frequency fit giving $d_0=0.0260401$ and $d_2=-1.92\times10^{-4}$. Thus $Q_t$ tends to $d_0h^3V_t\partial_{s_\parallel}V_t/\nu$.

Writing $T_B=y^6-3y^5+5y^4/2-y/2$ for the polynomial in \citet[equation 13d]{Balsa1998SecondaryFlow}, we obtain $2G=6T_B/5-27(y^2-y)/35$ after removing the depth mean by a pressure correction.

\section{Cylindrical Fourier full-gap method}\label{sec:si_fullgap}
For $r,z$ in units of $R$, $N_R=H^2/W$ and mode $\mathrm e^{\iu m\theta}$, define
\begin{equation}
 \mathcal L_m(\boldsymbol a)=
 \begin{pmatrix}
 \partial_ra_r&(\iu m a_r-a_\theta)/r&\partial_za_r\\
 \partial_ra_\theta&(\iu m a_\theta+a_r)/r&\partial_za_\theta\\
 \partial_ra_z&\iu m a_z/r&\partial_za_z
 \end{pmatrix},\;
 \mathcal D_m\boldsymbol a=\partial_ra_r+a_r/r+\iu m a_\theta/r+\partial_za_z.
 \label{eq:si_cyl_gradient}
\end{equation}
For $\mathcal E_m=(\mathcal L_m+\mathcal L_m^T)/2$, velocity and pressure tests $\boldsymbol v,q_p$ give
\begin{equation}
 \int_\Omega r\{\iota\boldsymbol a\boldsymbol\cdot\boldsymbol v
 +2N_R\mathcal E_m(\boldsymbol a):\mathcal E_{-m}(\boldsymbol v)
 -p\mathcal D_{-m}\boldsymbol v-q_p\mathcal D_m\boldsymbol a\}\sdd r\sdd z
 =-\int_\Omega r\boldsymbol F\boldsymbol\cdot\boldsymbol v\sdd r\sdd z .
 \label{eq:si_cyl_weak}
\end{equation}
Use $\iota=\iu$, $\boldsymbol F=0$ for the primary problem and $\iota=0$ for the mean. Pin pressure at one point for $m=0$. For primary amplitudes $\sum_m\boldsymbol a_m\mathrm e^{\iu m\theta}$ and mean convention $\boldsymbol c_0+\sum_{M>0}\operatorname{Re}(\boldsymbol c_M\mathrm e^{\iu M\theta})$, set $\boldsymbol G_d=\sum_{n-m=d}\mathcal L_n(\boldsymbol a_n)\boldsymbol a_m^*$. Then $\boldsymbol F_0=\operatorname{Re}\boldsymbol G_0/2$ and $\boldsymbol F_M=(\boldsymbol G_M+\boldsymbol G_{-M}^*)/2$. The shape forcing includes both cross products of base and shape fields.

At $r_b$ use $f\sgrad[(r+r^{-1})\cos\theta]$ for the base flow and $f\sgrad\Phi_1$ from \eqref{eq:si_phi_shape} for its shape derivative. The plates and base post satisfy no slip. At $r=1$ the shape derivative of the primary field is $\boldsymbol a^{(1)}=-\cos3\theta\,\partial_r\boldsymbol a^{(0)}$, where the superscript is the order in $\varepsilon$. Base and shape modes are $m=\pm1$ and $m=\pm2,\pm4$, respectively. For negative modes reverse the azimuthal component without temporal conjugation. Base mean modes $M=0,2$ vanish on all boundaries. With subscripts for shape order and harmonic, the mean derivatives at the post are
\begin{equation}
 \boldsymbol c_{1,3}=-\partial_r\boldsymbol c_{0,0},\quad
 \boldsymbol c_{1,5}=-\tfrac12\partial_r\boldsymbol c_{0,2},\quad
 \boldsymbol c_{1,1}=-\tfrac12\partial_r\boldsymbol c_{0,2}^*.
 \label{eq:si_mean_shape_bc}
\end{equation}
The mean vanishes at $r_b$. On triangles we recover tangential and vertical derivatives from weak traction with a quadratic boundary mass matrix and factor $-1/N_R$ at the post. Corner values vanish and continuity gives $\partial_r a_r^{(0)}=0$ there and along the post.

For the spectral wall and shape tests we use $N_R\mathcal L_m(\boldsymbol a):\mathcal L_{-m}(\boldsymbol v)$ in place of the strain term. On $0<z<H/2$, symmetry imposes $u_z=0$ and $\partial_z u_r=\partial_z u_\theta=0$ at the midplane. For $M=3,5$ we differentiate the wall polynomials directly in all three components.

\section{Meshes and coefficient extraction}\label{sec:si_fits}
Triangles use P2/P1 elements, sixth-order quadrature and $12f_r$ uniform depth intervals. Radial steps start at $0.25H/f_r$, grow by $1+0.08/f_r$ and are capped at $\min(0.3,2H/f_r)$. We truncate the last step at the boundary.

Wall and shape tests use continuous $Q_p/Q_{p-1}$ velocity and pressure on Gauss--Lobatto--Legendre nodes, with $p+3$ Gauss points per direction for assembly and depth integration. We double the half-gap integral and divide by $H$. At $W=128,256$ the $p=8$ meshes have 24--29 radial elements and five or six across the half-gap. The meshes are graded towards both cylinders and the plate.

We fit the $M$th depth-mean harmonic by joint least squares,
\begin{equation}
 \begin{pmatrix}q_r\\-\iu q_\theta\end{pmatrix}
 =M\begin{pmatrix}ar^{M-1}-br^{-M-1}\\ar^{M-1}+br^{-M-1}\end{pmatrix},\quad
 K_M^{\rm dec}=-Mb/H,\quad K_M^{\rm wall}=M(a-b)/H.
 \label{eq:si_fits}
\end{equation}
For figure 4(a) of the main text we average fits over $[1.4,2.2]$, $[1.5,2.8]$, $[1.6,2.8]$ and $[1.8,3]$. P2/P1 fits use sampled radii and trapezoidal depth sums over 1201 points. Spectral fits use 41 equally spaced radii per window.

At $W=0.25,1,4,16$ the spectral ratios for $p=6$ agree with those at $f_r=3$ within $4\times10^{-4}$. At $W=128$ and $f_r=3$ the four windows differ by up to $0.04$. For $W=128,256$ their range is below $10^{-4}$ at $p=8$. At $H=0.0125$ increasing $p$ from 8 to 10 on the same grid changes $\Gamma$ by less than $9\times10^{-6}$ at either frequency. An independent calculation uses sine and cosine modes, the strain form and a different mesh with degree 7 and 16 Gauss points per direction. It agrees within $3\times10^{-5}$ for these cases and for $H=0.025$, $W=128$.

\section{Shape-derivative gap study}\label{sec:si_diagnostics}
We use $r_b=6$, three-point Gauss integration on each P2 depth segment and the fit window $[1.5,3]$. Enlarging it to $[1.5,4]$ changes $A_M=K_M^{\rm wall}/K_M^{(1)}$ by less than $0.01\%$ at the two smallest gaps for $f_r\geq3.5$. The transferred gradients are $O(H^{-1})$. We increase $f_r$ from 2 in steps of 0.5. The largest $f_r$ is 3 at $H=0.10$, 3.5 at $H=0.05$ and 4 at both smaller gaps.

At each gap we fit $y=y_\infty+Cf_r^{-\gamma}$ by least squares, taking $\gamma=2,2.7,3.5$ and, with four or more levels, free $\gamma$ (giving $2.4$--$2.8$). Table~\ref{tab:si_shape_extrap} gives the mean and half-range of $y_\infty$. At $H=0.0125$ the finest-grid values are $A_3=0.966$ and $A_5=0.980$. All eight $p=6$ spectral results fall within the reported intervals. At the smallest gap, switching to $p=8$ and the other grading changes either value by less than $3\times10^{-4}$.
\begin{table}
\centering
\begin{tabular}{rrr}
$H$ & $A_3$ & $A_5$\\[3pt]
0.10 & $0.8302\pm0.0009$ & $0.9231\pm0.0007$\\
0.05 & $0.9028\pm0.0017$ & $0.9514\pm0.0013$\\
0.025 & $0.9480\pm0.0029$ & $0.9728\pm0.0022$\\
0.0125 & $0.9739\pm0.0060$ & $0.9863\pm0.0046$\\
\end{tabular}
\caption{Shape derivatives at $W=1$ and outer radius 6 divided by $36D$ for $M=3$ and $-80D$ for $M=5$. The $\pm$ values measure only the half-range of the mesh extrapolations.}\label{tab:si_shape_extrap}
\end{table}

\section{Strip discretization and convergence}\label{sec:si_mac}
The finite-element (FE) calculation uses \eqref{eq:si_modes}, P2/P1 transverse fields and a P2 approximation for $w$. We use length 8 and 80 depth intervals through $W=256$, then length 6 and 320 intervals.

The marker-and-cell (MAC) scheme uses centred differences on a staggered grid with reflected no-slip values and midpoint sums. The stream-function (SF) method subtracts the far field and a divergence correction. The solenoidal remainder has stream function $\psi$ satisfying $(\iu-N\Delta_\perp)\Delta_\perp\psi=0$. We compare the schemes in table~\ref{tab:si_convergence}.
\begin{table}
\centering
\begin{tabular}{rrrrr}
$W$ & SF, extrapolated & SF ratio & MAC, extrapolated & Chebyshev\\[3pt]
1 & 0.025849780 & 3.989 & 0.0258497578 & --\\
16 & 0.152531492 & 3.991 & 0.1525315558 & --\\
86 & 0.001482408 & 3.997 & 0.0014829 & 0.00148242\\
90 & $-0.002784260$ & 3.998 & $-0.0027837$ & $-0.00278424$\\
\end{tabular}
\caption{Strip coefficient on length-6 domains. The SF column extrapolates \eqref{eq:si_green_flux} at second order from 64, 128 and 256 depth intervals. The ratio compares consecutive differences. MAC extrapolates midpoint sums from 24, 48 and 96 intervals at $W=1,16$ and 96 and 192 at $W=86,90$. Chebyshev degrees are 44 in depth and 132 along the strip. Dashes mark comparisons omitted here.}\label{tab:si_convergence}
\end{table}
Over nine frequencies from $0.25$ to 256 the extrapolated SF values from direct integration and \eqref{eq:si_green_flux} differ by less than $4\times10^{-8}$. The unrounded FE values agree with SF within $1.1\times10^{-6}$ relative at $W=0.25,1,4,16$ and $2\times10^{-4}$ at $W=64,128,256$.

\section{Frequency coefficients and limiting behaviour}\label{sec:si_frequency}
Table~\ref{tab:strip_values} lists selected coefficients. SF extrapolation from 32, 64 and 128 depth intervals or twice as many agrees with Chebyshev to $6\times10^{-7}$ relative at fourteen sampled frequencies through $W=256$. At $W=86,90$ the printed values differ by at most $2\times10^{-8}$ in absolute terms (table~\ref{tab:si_convergence}). At the four higher frequencies tested the differences reach $7.43\times10^{-4}$ with 32, 64 and 128 depth intervals.

\begin{table}
\centering
\begin{tabular}{rrr@{\qquad\qquad}rrr}
$W$ & $D(W)$ & $K_S(W)$ & $W$ & $D(W)$ & $K_S(W)$\\[3pt]
0.01 & 0.00026040 & 0.0003885 & 64 & 0.030454 & 0.1826\\
1 & 0.0258498 & 0.03860 & 128 & $-0.0337797$ & 0.1293\\
16 & 0.152531 & 0.2694 & 512 & $-0.1202$ & 0.06396\\
32 & 0.101799 & 0.2418 & 4096 & $-0.180$ & 0.02231\\
\end{tabular}
\caption{Eulerian flux coefficient $D$ from \eqref{eq:si_green_flux} and depth-mean Stokes-drift coefficient $K_S$ from \eqref{eq:si_stokes}. Chebyshev degrees in $(X,\zeta)$ and strip length are $(56,44)$ and 8 through $W=256$, then $(96,64)$ and 6. We print up to six significant digits for $D$ where both methods round alike.}\label{tab:strip_values}
\end{table}

SF solutions at $W=87.2,87.36,87.5$, extrapolated from 128 and 256 depth intervals, locate the zero at $W_*=87.3633$ by quadratic interpolation. Two Chebyshev implementations give zeros within $4\times10^{-5}$ and all give $D'(W_*)=-1.08\times10^{-3}$. The 141 samples in figure 3(a) of the main text, with neighbouring frequencies at most $14\%$ apart, change sign once, between $W=86.99$ and $90$. Additional solutions give the maximum $D=0.157006$ at $W=12.507$.

We locate the wall zeros at finite gap by interpolation (table~\ref{tab:si_zero}). At $f_r=4$ we interpolate a quadratic through the three nearest frequencies spaced by 2. Other levels use the bracketing pair with the same curvature correction. At $f_r=6$ the brackets are $[91,93]$, $[94,96]$ and $[100,104]$. Between $f_r=5$ and $6$ the zero changes by at most $0.01$. At $f_r=6$ individual windows differ from the zero of the mean fit by at most $0.03$, and moving the outer radius from 4 to 6 on the $f_r=3$ mesh shifts the zero by at most $0.02$. A least-squares fit with fixed intercept gives $W_*(1+1.70H)$, with residuals below $0.06$.

The spectral-element solver places these zeros at $91.112$, $94.836$ and $102.234$, within $0.02$ of the values at $f_r=6$. We use secants on $[91,92]$, $[94,96]$ and $[101,103]$, correcting their roots to first order with the curvature of $-4D$ estimated at $86,W_*,90$. This correction moves each zero by less than $0.008$.

\begin{table}
\centering
\begin{tabular}{rrrrrr}
$H$ & $f_r=3$ & $f_r=4$ & $f_r=5$ & $f_r=6$ & $[W_*(H)/W_*-1]/H$\\[3pt]
0.025 & 91.053 & 91.057 & 91.091 & 91.095 & 1.708\\
0.05 & 94.667 & 94.775 & 94.837 & 94.843 & 1.712\\
0.10 & 102.099 & 102.204 & 102.226 & 102.235 & 1.702\\
\end{tabular}
\caption{Zero $W_*(H)$ of the wall-extrapolated exterior-circle coefficient $K_2^{\rm wall}$ at finite gap for $n=1$ and outer radius $4$, by mesh level $f_r$. The extra digits resolve changes between meshes. The last column uses the $f_r=6$ zero and $W_*=87.3633$.}\label{tab:si_zero}
\end{table}

For $n=1$, the leading thin-gap ratio of the depth-mean to midplane Eulerian quadrupole amplitudes is $2H|D/g(1/2)|$. It tends to $7.78H$ as $W\to0$, vanishes at $W_*$ and is $3.1H$ at $W=256$. At $H=0.05$, $W=1$, $r=1.5$ and $r_b=4$ the full-gap ratio is $0.233$. The leading midplane profile changes sign at $W=442.34$, consistent with \citet[figure 2c]{ZhangRallabandi2023Streaming}.

For an unbounded exterior the displaced potential is $\Phi=UR[r+(1+2H\widehat\ell)/r]\cos\theta$. For $\widehat{\boldsymbol u}=f\sgrad\Phi$, the Stokes drift $-\operatorname{Im}[(\widehat{\boldsymbol u}^*\boldsymbol\cdot\sgrad)\widehat{\boldsymbol u}]/(2\omega)$ gives
\begin{equation}
 \frac{\langle u_{S,r}\rangle_z}{U^2/(\omega R)}=HK_Sr^{-3}\cos2\theta,\qquad
 K_S=-2\operatorname{Im}(\widehat\ell)\int_0^1|f|^2\sdd\zeta,
 \label{eq:si_stokes}
\end{equation}
also obtained by averaging \citet[equation A7]{ZhangRallabandi2023Streaming}. We find $K_S>0$ with a maximum of $0.270$ near $W=17$. The sampled $K_L=-4D+K_S$ changes sign once over $0.01\leq W\leq4096$, at $W=53.01$, or $844\,\mathrm{Hz}$ for the water-filled gap in the main text.

For large $W$, put $X_\delta=X\sqrt{W/2}$. Away from the plates, $\phi=1-\mathrm e^{-(1+\iu)X_\delta}$, $\sqrt{W/2}\chi_X=-X_\delta+(1-\mathrm e^{-(1+\iu)X_\delta})/(1+\iu)$ and $\chi_\zeta=0$. Their quadratic forcing gives the classical planar slip $-3V_t\partial_{s_\parallel}V_t/(4\omega)$ \citep{Nyborg1958Boundary,Riley2001SteadyStreaming}. The plate-selected core profile is $g_{\rm core}=-[1-6\zeta(1-\zeta)]/4$, twice the thin-Stokes-layer limit of $F_\parallel$ in \citet[\S\,3.2]{ZhangRallabandi2023Streaming}. The remaining $X=O(1)$ excess is harmonic with wall value $-3/4-g_{\rm core}$. The half-strip harmonic extensions of $1$ and $1-6\zeta(1-\zeta)$ have area integrals $7\upzeta(3)/\uppi^3$ and $7\upzeta(3)/\uppi^3-93\upzeta(5)/\uppi^5$, respectively. Hence
\begin{equation}
 D_\infty=-\frac{7\upzeta(3)}{2\uppi^3}-\frac{93\upzeta(5)}{4\uppi^5}
 =-0.2144697381.\label{eq:si_Dinfty}
\end{equation}
Consistent with an $O(W^{-1/2})$ correction, $W^{1/2}(D-D_\infty)$ is $2.13$, $2.16$, $2.18$ and $2.20$ at $W=512$, $1024$, $2048$ and $4096$.

\section{Weighted flux integral}\label{sec:si_adjoint}
On $\mathcal S=(0,\infty)\times(0,1)$ let $\tau$ solve $-\Delta_\perp\tau=1$ with zero wall and plate values and bounded far field. Put $S=F_t-|f|^2/2$. Green's identity gives

\begin{equation}
 D=-W\int_{\mathcal S}\tau S\sdd X\sdd\zeta-\int_0^1\partial_X\tau(0,\zeta)\,g\sdd\zeta.
 \label{eq:si_green_flux}
\end{equation}

At $W=0.01$ the two terms are approximately $0.025754W$ and $0.000286W$. As $W\to\infty$ they tend to $-0.2035$ and $-0.0109$. Convection dominates both limits.

\section{Tracer drift at finite gap}\label{sec:si_finite}
In units of $R,U$, let the primary amplitudes be $A\cos\theta$, $B\sin\theta$ and $C\cos\theta$ in cylindrical order. With time factor $\mathrm e^{\iu\omega t}$, the radial Stokes drift in units of $U^2/(\omega R)$ is
\begin{equation}
 u_{S,r}=-\tfrac12\operatorname{Im}\left[(A^*\partial_r A+C^*\partial_z A)\cos^2\theta
 -B^*(A+B)\sin^2\theta/r\right].
\end{equation}
Integrating the vertical term by parts with $C=0$ at the plates and $\partial_z C=-\partial_r A-(A+B)/r$ gives
\begin{equation}
 \langle u_{S,r}\rangle_z=-\frac{\cos2\theta}{2r}\operatorname{Im}\langle B^*A\rangle_z .
 \label{eq:si_depthdrift}
\end{equation}
The axisymmetric radial mean vanishes for drift by this identity and for streaming by continuity and impermeability.

We use the S6 strain form with Chebyshev--Lobatto $Q_p/Q_{p-1}$ elements and $2p+2$ Gauss points per direction. For $H\leq0.10$ the graded mesh has four elements across the half-gap. For these gaps we integrate the second angular harmonic in (S12.1). At $r=1.5$ the product formula changes $\mathcal K_S$ by at most $5\times10^{-5}$.

At $p=6$ we interpolate $\mathcal K_L$ quadratically at three frequencies spaced by 3 about $W=56,59,65$ in order of increasing gap for $r_b=4$. Direct solutions at the interpolated zeros give $|\mathcal K_L|<5\times10^{-6}$ for both outer radii. At $r_b=4$, dividing the change on raising $p$ to 7 by the local slope gives an estimated shift below $0.01$ in $W$. At $r_b=6$ we lower the three central frequencies by one. The zeros change by at most $0.05$. For $\mathcal K_E$ we use secants on $[90,92]$, $[94,96]$ and $[101,103]$ at $r_b=4$. A $p=7$ solution near each secant zero gives an estimated shift below $0.005$ using the secant slope.

For $H=0.10$ an independent vector-Laplacian calculation at $p=8$ gives $\mathcal K_L=-0.00190$ at $W=64$ and $+0.00302$ at $W=65$.

For $H=0.80$, $r_b=20$ we use \eqref{eq:si_depthdrift} at $p=6$. At $r=1.5,3$ the secant brackets are $[202,203]$, $[151,152]$ for tracers and $[279,280]$, $[208,209]$ for the Eulerian mean. Raising $p$ to 7, changing the mesh grading or moving $r_b$ to 26 shifts the estimated zeros by less than $0.02$ in $W$, using one nearby solution per zero and the original secant slope. At $W=178$ we interpolate $\mathcal K_L$ on a radial grid of spacing $0.01$ by a shape-preserving cubic. The zero shifts by less than $0.0002$ in these tests. Independent staggered finite differences give the same radial zero to three decimals and the four frequency zeros to one. Before locating zeros we extrapolate coefficients quadratically in $n^{-2}$ with $n=36,48,60$ cells per half-gap for the radial test and $24,36,48$ for the frequency tests.

For the three runs in \citet[\S\,4.2]{ZhangRallabandi2023Streaming}, $(H,W)\simeq(0.27,48)$, $(0.64,72)$ and $(0.80,145)$. We use unrounded parameters, $\nu=10^{-6}\,\mathrm{m}^2\,\mathrm{s}^{-1}$ and $r_b=14,16,20$, respectively. The outer boundary is circular.